# Towards fast and accurate dose calculation for Very High-Energy Electron therapy: a comparison of analytical, Monte Carlo, and AI approaches

Elena Fogazzi[1,2*], Samir Shivaji Schulz[3,4], Louis Ermeneux[1,2], Andreas Bratel[5], Eric Landström[5], Niklas Wahl[2,6] and Ludovic De Marzi[1,2,7*]

1. Institut Curie, PSL Research University, Radiation Oncology Department, Campus universitaire, bâtiment 101, Orsay 91898, France
2. Institut Curie, PSL University, CNRS UMR9029, Inserm U1353, Imaging, Innovative Radiation Therapy, and Systems Medicine, Orsay, Saint-Cloud, Paris, France
3. Department of Medical Physics in Radiation Oncology, German Cancer Research Center – DKFZ, Im Neuenheimer Feld 280, D-69120, Heidelberg, Germany
4. Faculty of Physics and Astronomy, Heidelberg University, Heidelberg, Germany
5. RaySearch Laboratories AB, Stockholm, Sweden
6. National Center for Radiation Research in Oncology (NCRO), Heidelberg Institute for Radiation Oncology (HIRO), Heidelberg, Germany
7. Université Paris-Saclay, Paris, France

* Corresponding authors:

Elena Fogazzi
elena.fogazzi@curie.fr
Institut Curie, Campus universitaire, bâtiment 101, Orsay 91898, France

Ludovic De Marzi
ludovic.demarzi@curie.fr
Institut Curie, Campus universitaire, bâtiment 101, Orsay 91898, France

## Acknowledgments

This work benefited from State funding managed by the Agence Nationale de la Recherche under the France 2030 program under the reference ANR-24-FRAT-0001. The OpenTOPAS simulations were performed in the TGCC cluster, resources under allocation 2021-A0100312447 made by GENCI. This work was also partially funded by RaySearch under grant CT13287. S.S. Schulz and N. Wahl acknowledge funding by the Deutsche Forschungsgemeinschaft (DFG), Project No. 457509854.

## Conflict of Interest Statement

The authors from RaySearch Laboratories are all employees of the company. All the other authors have no relevant conflicts of interest to disclose.

# Abstract

*Background:* Very high-energy electron (VHEE) beams are a promising modality for FLASH radiotherapy (RT). They combine deep tissue penetration with the potential to spare normal tissue at ultra-high dose rates (UHDR). Clinical translation of VHEE-FLASH RT, however, requires dose calculation tools that are both accurate and fast enough to support treatment planning, plan verification and, potentially, real-time delivery control.

*Purpose:* To benchmark the dosimetric accuracy and computational speed of current VHEE dose calculation methods, and to assess whether an artificial neural network-based dose engine can serve as an accurate, ultra-fast alternative to conventional approaches.

*Methods:* An ideal pencil-beam scanning VHEE beamline (100, 150 and 200 MeV) was considered. Three dose engines were compared: a long short-term memory (LSTM) model, applied here to VHEE beams for the first time; an analytical pencil-beam algorithm (PBA) based on convolution/superposition; and a fast Monte Carlo (fast-MC) algorithm implemented in a new version of a commercial treatment planning system. MC simulations in OpenTOPAS served as ground truth. The evaluation followed three steps of increasing complexity: (1) single pencil beams in homogeneous and heterogeneous water phantoms, with inserts spanning 0.001–4.54 $g/cm^3$ (air to titanium); (2) single pencil beams at different gantry angles and isocenter positions in 5 head-and-neck and lung patient CTs; and (3) full treatment plans in five additional head-and-neck and five additional lung patients. Accuracy was quantified with 3D gamma analysis (2%/2 mm), and calculation times were recorded.

*Results:* In phantoms, fast-MC and LSTM achieved comparable accuracy, with median gamma passing rates above 99%. The largest deviations occurred with metallic inserts (minimum 95%). PBA reached median passing rates above 97%, with the lowest values in the presence of high-density inserts. In patient geometries, fast-MC and LSTM exceeded 98% for both single beams and full plans. PBA, by contrast, showed discrepancies in regions with steep density gradients, such as lung–tissue interfaces. For a single pencil beam, fast-MC and PBA each required about 5 s, two orders of magnitude faster than reference MC, while the LSTM required only about 17 ms.

*Conclusions:* This study provides a comprehensive benchmark of analytical, MC-based and neural network-based dose calculation methods for VHEE RT, in both simplified and clinical geometries. The LSTM achieved dosimetric accuracy comparable to MC while offering high computational efficiency at the single pencil beam level. Such performance is particularly promising for UHDR-VHEE delivery, where it could support real-time or near-real-time applications such as delivery monitoring, gating and verification.

# 1 Introduction

Conventional high-accuracy dose calculation in radiotherapy (RT) relies on Monte Carlo (MC) simulations, which provide a detailed description of particle transport and energy deposition (Park 2021). However, this level of accuracy comes at a high computational cost, with calculation times typically ranging from seconds to hours, making MC methods unsuitable for time-critical clinical applications requiring dose estimates within fractions of a second to a few seconds. Faster dose calculation strategies could have a significant impact on treatment planning and quality assurance workflows, and are becoming increasingly important for emerging RT paradigms that rely on rapid dose estimation and verification, such as adaptive RT (Glide-Hurst 2021) and FLASH RT (Favaudon 2014). Although these applications operate on different timescales, they share the need for fast and reliable dose computation. In adaptive RT, dose estimation may support treatment adaptation in response to anatomical changes or motion, typically within a real-time or near-real-time feedback loop. In FLASH RT, the challenge is even more stringent, as an entire fraction may be delivered in less than 100 ms, with the so-called ultra-high dose-rate (UHDR) delivery modality. Safe FLASH delivery therefore requires the integration of ultra-fast dose monitoring with equally fast dose calculation and control systems, enabling real-time verification of the delivered irradiation conditions and, potentially, rapid intervention during treatment delivery (Bazalova-Carter 2025).

Current fast computational solutions include some implementations accelerated through parallel computing on multi-core central processing units (CPUs) or graphics processing units (GPUs) (e.g. Fracchiolla 2021, Rinaldi 2025, Gadoue 2025). However, these approaches, which can reduce full-plan dose estimation to the order of seconds, may still fall short of the speed requirements of FLASH delivery and other advanced RT techniques, where computation times on the order of milliseconds may be needed. In this context, the rapid development of artificial intelligence (AI) has generated increasing interest in AI-driven approaches for treatment planning and verification, as these may offer a powerful alternative for ultra-fast dose estimation.

Recent studies have demonstrated the feasibility of artificial neural networks, trained on MC-generated data, to rapidly predict three-dimensional (3D) dose distributions for a given geometry and particle field, achieving sub-second computation times with near-MC accuracy. These methods mainly follow two strategies. In the first, the network starts from the result of a fast but approximate dose calculation and refines it to better match MC accuracy (Wu 2021, Zhang 2022). In the second, the network directly predicts the dose contribution of each single pencil beam (SPB), and the total dose is reconstructed by combining all beam contributions (Neishabouri 2021, Pastor-Serrano 2022). While both strategies have been shown to be extremely fast and accurate, the second is more flexible because it enables single-spot estimation, making it particularly well suited for real-time optimization and adaptive RT.

In the context of UHDR and FLASH RT, very high-energy electron (VHEE) beams have emerged as a compelling particle candidate. VHEE beams, typically in the range of 100-250 MeV, have recently regained interest as a promising modality for the treatment of deep-seated tumors, including targets located beyond 10 cm depth (Böhlen 2021). Compared with conventional clinical electrons, VHEE beams provide substantially larger penetration depths and may offer dose conformity and lateral penumbra comparable to advanced photon techniques (Böhlen 2023), while being less affected by tissue heterogeneities than other charged-particle modalities (Lagzda 2020). From a technological perspective, VHEE could represent a more compact and potentially less expensive alternative to proton therapy, due to the lower magnetic rigidity of electrons and the possibility of using smaller magnets and shorter accelerator sections. In addition, their compatibility with UHDR delivery makes VHEE beams a strong candidate for translating FLASH RT toward clinical implementation. However, the clinical translation of VHEE-FLASH RT requires dose calculation tools that are not only accurate, but also fast enough to support treatment planning, verification, and potentially real-time delivery control.

In this context, this study evaluates the performance of different VHEE dose calculation approaches across geometries of increasing complexity, ranging from simplified water phantoms to realistic patient anatomies. To this end, a SPB neural network approach was applied to VHEE beams for the first time and compared with a recently developed analytical model based on pencil beam convolution/superposition and a MC algorithm implemented in a new version of a commercial treatment planning system. Independent MC simulations were used as the ground truth for the evaluation of all three approaches. Through this comparison, we aim to quantify the dosimetric accuracy of each method and assess the potential of AI-based dose estimation as an accurate and ultra-fast alternative to conventional dose calculation strategies for VHEE applications.

# 2 Methods

## 2.1 Dose calculation tools

### 2.1.1 Monte Carlo simulations

In this study, MC simulations using the OpenTOPAS toolkit (Faddegon 2020) were considered as the ground truth for dose validation. Hereafter, this dose calculation approach is referred to as reference-MC. A detailed description of the main simulation parameters used in this study for all targets is provided in **Table 1**.

As an additional MC-based tool for comparison, the RayStation 2024A DTK research version (v15.0.110.185) for VHEE was also evaluated, using the Electron Monte Carlo v5.1 algorithm (RaySearch Laboratories, Stockholm, Sweden). Beamline commissioning was performed using reference-MC dose profiles in air as reference, defining the spot size and divergence. Dose-to-medium quantities were exported for all investigated targets. RayStation calculations were performed on a GPU workstation: Intel Core i9-14900K, RTX6000-Ada 48 GB WDDM GPU-128 Gb RAM. Hereafter, this dose calculation approach is referred to as fast-MC.

**Table 1.** Summary of the main characteristics of reference-MC simulations.

| Item | Description |
| --- | --- |
| *Code* | OpenTOPAS v4.0 (based on Geant4.11.1.3) |
| *Validation* | Benchmark against an algorithm based on the Fermi-Eyges theory of multiple Coulomb scattering was performed for PBS calculations (Ronga 2023). |
| *Hardware* | Simulations were performed on the Joliot-Curie Rome computational cluster using AMD-Rome (Epyc) 2.6 GHz 128-core CPUs. |
| *Source description* | A detailed description of the investigated VHEE source model and beamline geometry can be found in a previous work (Ronga 2023). Briefly, a Gaussian, monoenergetic electron source with nominal energies of 100, 150, or 200 MeV was positioned 190 cm upstream of the isocentre, with two scanning magnets located at 95.1 cm and 134.4 cm upstream of the isocentre. |
| *Cross-sections* | The TOPAS simulations were run with standard Geant4 physics cross section data files from the physics list with following modules : "g4em-standard_opt4", "g4h-phy_QGSP_BIC_HP", "g4decay", "g4ion-binarycascade", "g4h-elastic_HP", "g4stopping" and "tsphotoneutron". |
| *Transport parameters* | Cuts for all particle productions were set to 0.01 mm. In all the simulations, the parameters for the minimum and maximum EM range were set to 100 eV and 230 MeV, the number of bins per decade for stopping power and lambda bins were set to 220. |
| *Scored quantities* | The TOPAS *DoseToMedium* discretized volume scorer was used to score absorbed doses. |

### 2.1.2 AI dose calculations

Neishabouri et al. (Neishabouri 2021) demonstrated that long short-term memory (LSTM) neural networks are well suited for proton dose calculation tasks, including pencil-beam configurations in both simplified phantom geometries and clinical scenarios, across different energies. Building on this approach, Pastor-Serrano and Perkó (Pastor-Serrano 2022) improved computational speed and accuracy by integrating the sequence model within a convolutional encoder-decoder architecture. The model developed in this study combines these two approaches, embedding a LSTM network within a similar convolutional encoder-decoder architecture and adapting it to VHEE dose calculations.

The presented neural network predicts the 3D dose map on the same voxel grid of the target computed tomography (CT) input. The model input geometry is defined as a cuboid aligned with the central axis of the beamlet and represented as a sequence of 2D slices perpendicular to the beam direction, allowing the LSTM network to propagate information along the predominant direction of particle transport. Before training or inference, the cuboids are interpolated from the target CT with the chosen grid resolution and cropped.

Each slice is first processed independently by a convolutional encoder, consisting of two convolutional stages. The first applies a $7 \times 7$ convolution with stride 4 and 64 filters, followed by group normalisation with 16 groups and a ReLU (Rectified Linear Unit) activation. The second applies a $3 \times 3$ convolution that reduces the representation to 12 channels, followed by group normalisation with 4 groups and ReLU. The resulting latent representations form a sequence of tokens that is processed by a single-layer LSTM with a hidden size equal to the latent-vector size. The LSTM hidden states are then passed to the decoder to reconstruct the dose distribution slice by slice. Each hidden state is reshaped into 12 feature maps and upsampled to the input resolution using a $7 \times 7$ transposed convolution with stride 4 and 64 filters, followed by group normalisation and ReLU. A final $3 \times 3$ convolution maps the resulting features to a single predicted dose slice.

The networks were trained by minimizing the mean squared error between the predicted and target normalized dose over all voxels of the input cuboid. In this study, reference-MC output dose calculations were used as reference. Training was performed using the Adam optimizer (Kingma 2017) with a one-cycle learning-rate schedule updated after each batch. The learning rate increased from $4.33 \times 10^{-4}$ to a maximum of $10^{-3}$ and subsequently decreased to $10^{-5}$ by the end of training, using a batch size of 32 per GPU. Training was performed on four Tesla V100-SXM2-32GB GPUs, while subsequent evaluations used a single GPU.

For treatment plan calculations, the trained patient models were integrated into the open-source treatment planning toolkit pyRadPlan (Becher 2025). The calculation runs on the GPU in PyTorch. Treatment plan doses were computed by replacing the pencil beam kernel of the pencil beam scanning dose calculation with the LSTM-based surrogate dose calculation models. During calculation the cuboids are extracted from the CT, as performed during training data preparation, and the resulting output dose is interpolated onto the dose calculation grid. The result is stored as one column of a sparse dose-influence matrix, which can later be used for fluence optimization.

Hereafter, this dose calculation approach is referred to as LSTM.

### 2.1.3 Analytical dose calculations

Analytical dose calculations were performed using the VHEE implementation available in the open-source treatment planning toolkit matRad (matRad v3.1.0 *Cleve*) (Wieser 2017). The investigated VHEE beamline had previously been implemented in this version of matRad (Sitarz 2025), and was therefore included in this study as an additional dose estimation approach for comparison. Briefly, the VHEE implementation in matRad follows a specific pencil-beam algorithm (PBA) framework and relies on a machine database generated from a theoretical double-Gaussian model based on Fermi-Eyges multiple Coulomb scattering theory. The model was configured for 100, 150, and 200 MeV beams. In this study, the initial single-beam sigma in air at isocentre was set to 5 mm. The lateral dose calculation cutoff parameter was tested and set to a default value of 150 mm (Sitarz 2025). Computations were performed on the same workstation as fast-MC. Hereafter, this dose calculation approach is referred to as PBA.

## 2.2 Geometries and test cases

An overview of the targets and configurations investigated in this study is presented in **Figure 1**, while their characteristics are described in detail in the following subsections.

### 2.2.1 Phantoms

The dose calculation tools were first validated on simple phantom geometries, following an approach similar to Neishabouri et al. (Neishabouri 2021). Cuboid inhomogeneities with varying dimensions ([0.24, 11.76] $cm^3$) and densities ([0.001, 4.54] $g/cm^3$) were randomly placed within a ($20×20×20$) $cm^3$ water box phantom with variable density ([0.8, 1.1] $g/cm^3$) (see *Supplementary S1* for material details). For this study, 2815 phantom samples were generated, as well as their corresponding reference-MC dose distributions for SPB at 100, 150 and 200 MeV, at 0 deg. For LSTM-based dose estimation, the dose calculation region was restricted to approximately ±15 mm around the beam axis in the plane perpendicular to the beam direction, resulting into input cuboid of $80×15×15$ voxels, with an isotropic voxel size of 2 mm. This reduced the computational cost by focusing the network on the clinically relevant region, defined as voxels receiving more than 2% of the maximum dose. A latent representation of 108 features per slice was then obtained. The model has $1.7×10^5$ trainable parameters and the model training takes about 1 hour. Moreover, assuming an axially symmetric incident beam, the dataset was augmented by applying identical rotations around the beam axis and lateral reflections to both CT and corresponding dose cubes, thereby preserving the physical relationship between tissue heterogeneities and dose deposition. Because neural networks are not intrinsically invariant to rotations or spatial shifts, these augmented samples provide additional informative training examples, increasing the dataset size by a factor of 6, corresponding to four 90 deg rotations, and two in-plane splits, one per axis orthogonal to the beam direction. This resulted in a total of 16 890 samples. The dataset was split according to a 60%–20%–20% scheme, with 10 134 samples used for training, 3378 for validation and hyperparameter tuning, and 3378 held out for testing. For the comparison presented in this study, however, the reported test set was restricted to non-augmented test samples. This choice ensured that both LSTM and PBA were compared to reference-MC on the same independent physical configurations, while avoiding an over-representation of augmented samples in the PBA reported statistics. Moreover, to ensure a balanced assessment across materials and heterogeneity configurations, the final reported test set included the same number of samples per material: 220 samples for each of the 9 materials, resulting in a total of 1980 test samples. Fast-MC calculations were instead performed on a representative subset of 5 samples per material (for a total of 45 samples) due to workflow constraints associated with data import and processing in the planning system.

As a further independent validation test, a SPB (at 100, 150 and 200 MeV at 0 deg) in a ($20×20×20$) $cm^3$ homogenous (1.0 $g/cm^3$) water box was tested.

For these phantom tests, $10^6$ primary particles were used in reference-MC, corresponding to a relative error below 0.5% for all the three energies, The statistical uncertainty of reference-MC dose calculations was estimated using the same approach implemented in the fast-MC toolkit for MC absolute dosimetry. Briefly, the dose was calculated from 12 independent batches generated with different random seeds. The voxel-wise variance was estimated across batches, and the standard error of the mean was divided by the mean dose in voxels receiving more than 50% of the maximum dose to obtain the relative statistical uncertainty (Janson 2024). Fast-MC calculations were performed selecting statistical uncertainties of 0.5%. Unlike MC simulations, PBA do not exhibit statistical uncertainty. Its uncertainty should instead be interpreted systematically and arises from model accuracy. In this work, this accuracy was assessed by comparing PBA dose calculations against reference-MC reference simulations in different geometries, following a validation strategy similar to the one reported by Sitarz et al. (Sitarz 2025).

### 2.2.2 Patient cases

Real clinical scenarios were considered to further test the dose calculation algorithms. In particular, lung and head-and-neck (H&N) patients were selected from the Institut Curie database. Fully anonymized computed tomography images were used, and all procedures complied with the ethical standards, guidelines, and regulations of the institutional ethics committee. Lung cases were selected as representative of deep-seated targets with large calculation volumes, involving pronounced anatomical heterogeneity due to the presence of low-density lung tissue and thoracic bones. The H&N site was selected because of the complex anatomical heterogeneity of this region, including air cavities, bone structures, and substantial tissue-density variations.

Five lung and five H&N patients were selected to generate (100, 150 and 200 MeV) SBP samples for training the LSTM network. For each patient, 540 samples were generated by sampling the beam orientation in 10 deg increments in [0, 350] deg range, combined with 15 different isocenter positions shifted by 10 mm along the cranio-caudal direction to cover the target region. The total number of samples was increased by a factor 6 through data augmentation, as described in the previous section. In contrast to phantom investigations, a 70%-15%-15% split was adopted, resulting in 405 original test samples, with an average of 81 samples per patient. For fast-MC, 9 samples per patient were selected, chosen among different angles and isocenter location. The same statistical uncertainty as phantom SPB cases was adopted. For LSTM-based dose estimation, the dose calculation region was restricted to approximately $\pm 36$ mm around the beam axis in the plane perpendicular to the beam direction, resulting into input cuboid of $350 \times 36 \times 36$ voxels, with an isotropic voxel size of 2 mm. This gives a latent representation of 768 features per slice. The patient model has $4.8 \times 10^6$ trainable parameters and the training of each patient model required approximately 15 hours. Specifically, the trained models are specific to the phantom and patient cases as well as the energy and the treatment sites in the patient case.

To assess the generalization capability of the model, five lung and five H&N monoenergetic treatment plans (TPs) were evaluated. The test was evaluated on previously unseen patients, i.e., patients not included in the neural network training set. These patients were selected to include diverse target locations and sizes, with volumes ranging from 5.7 to 325.6 $cm^3$, while the number of beam ranges between 3 and 7 (see *Supplementary S2* for plan details). The beam directions have been maintained for all the three energies: 100, 150 and 200 MeV. The number of particles simulated in reference-MC was reduced to a maximum on the order of $10^5$ per spot, resulting in an estimated uncertainty within 1.5% per spot, according to the previous section. For fast-MC, the MC uncertainty was set to 1%. For LSTM-based dose estimation, the dose calculation region was restricted to the patient-body ROI.

## 2.3 Comparison metrics

All the dose maps have been calculated and exported with a $(2 \times 2 \times 2)$ $mm^3$ dose grid resolution. Then, for the comparison of dose calculations performed with the different tools, all dose distributions were normalized. For the water-box SPB simulations, dose distributions were normalized to the dose at a reference point located 8 mm-deep along the central beam axis, upstream of any inhomogeneity. For the patient SPB cases, an analogous reference point was placed 10 mm inside the body along the beam direction. The slightly larger depth was chosen to ensure that the normalization point was sufficiently separated from the air–body interface, thereby limiting the influence of local surface irregularities and voxelization effects on the normalization. For the patient TP analysis, dose distributions were normalized such that the mean dose to the PTV was equal to the prescribed dose. For all test samples, a global 3D gamma-index analysis (Low 1998) was performed using 2%/2 mm criteria, a 5% dose threshold and two interpolation steps. In addition, for patient plans, dose metrics were calculated for the relevant regions of interest (ROIs).

Finally, dose calculation times were compared across the different tools and methods as an additional performance metric.

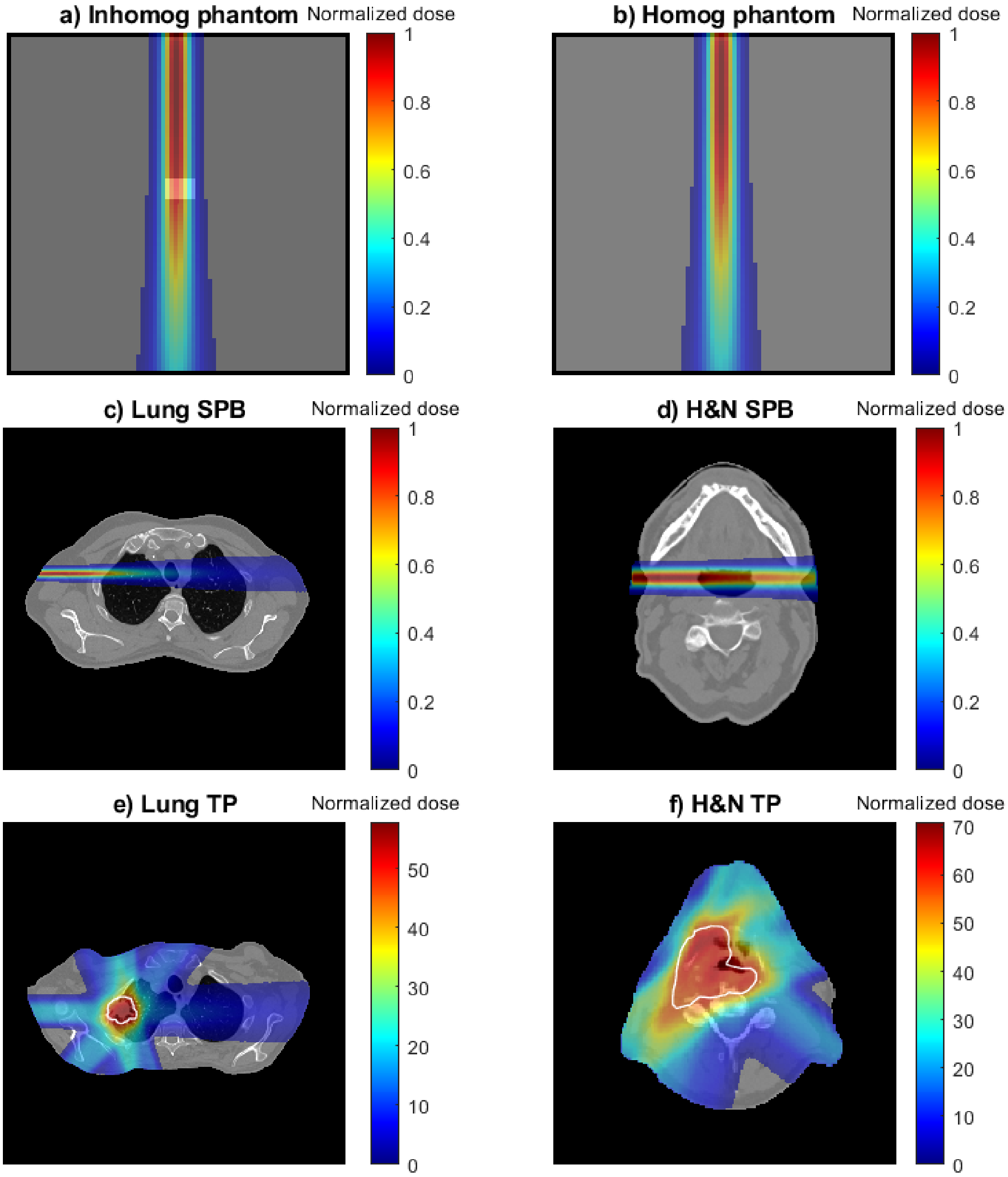

**Figure 1:** Representative dose distributions overlaid on CT images for the six main configurations investigated in this study, at 150 MeV: **a)** inhomogeneous water box (case B100 BONE) SPB, **b)** homogeneous water box SPB, **c)** lung patient SPB, **d)** H&N patient, SPB, **e)** lung patient (Pt 1) TP, **f)** H&N patient (Pt 1) TP. For TPs cases, the PTV ROI is highlighted with a white contour.

# 3 Results

Pass rates from the 3D gamma-index analysis are reported in **Figure 2** for all SPB inhomogeneous phantom cases. Overall, median pass rates remained above 97% for all the three computational tools, as also summarized in **Figure 3**. Across the three investigated energies, LSTM and fast-MC showed higher pass rates than PBA, consistently exceeding the commonly adopted 95% acceptance threshold. For each dose calculation tool, the best agreement was observed at 200 MeV. PBA outliers with pass rate below 90% were mainly associated with teflon and titanium inserts (see *Supplementary* Figures S1–S3), as expected given that these materials are not tissue-equivalent. Conversely, the highest agreement was observed for water and muscle inserts. For the homogeneous water-box test, all dose calculation tools achieved a 100% pass rate (**Figure 3**).

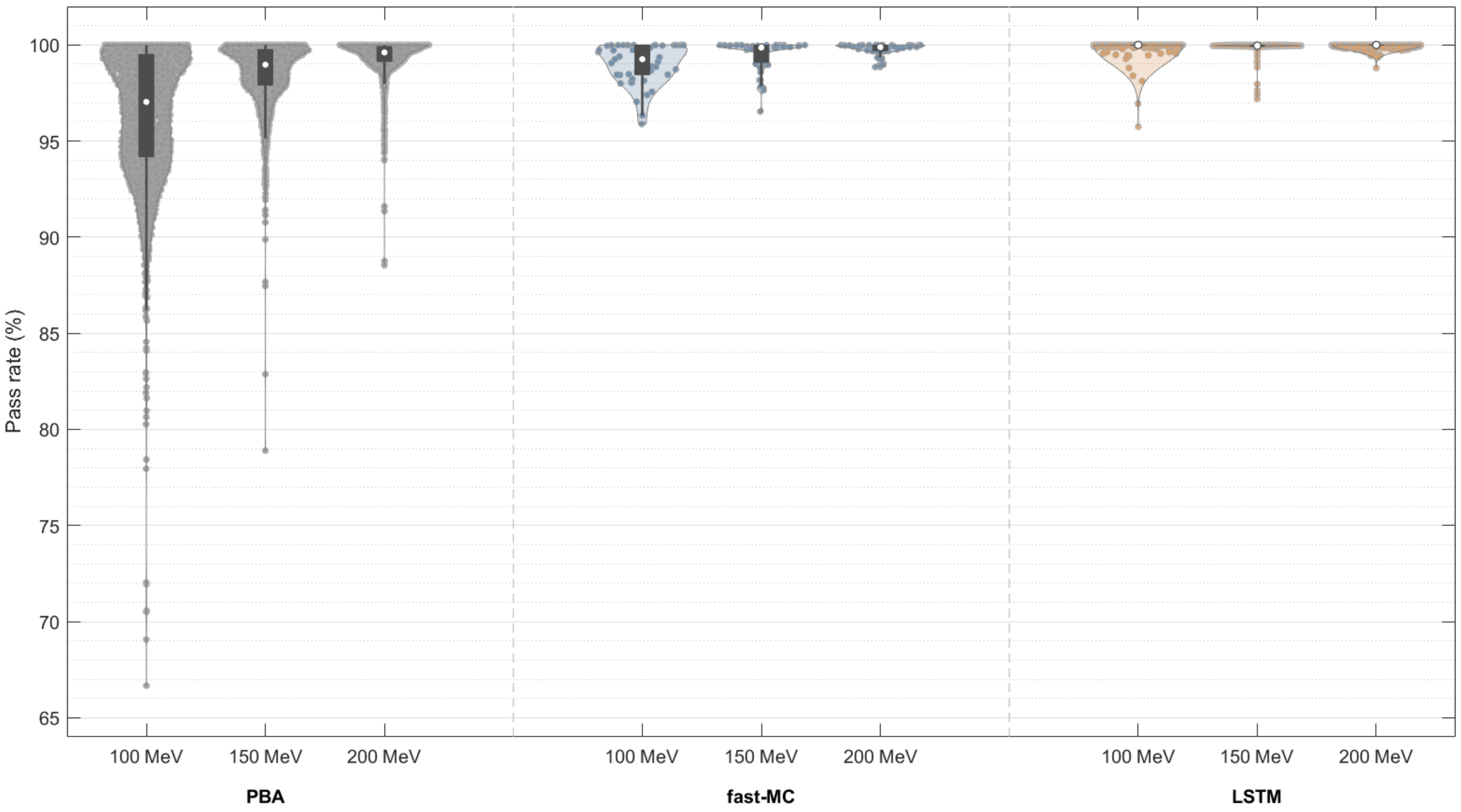

**Figure 2:** Distribution of gamma-index pass rate values for the inhomogeneous phantom SPB cases, shown for the three investigated beam energies and the three dose calculation tools. In each violin plot, the white dot indicates the median, the thick central bar represents the interquartile range, and the violin width reflects the kernel density distribution of the data.

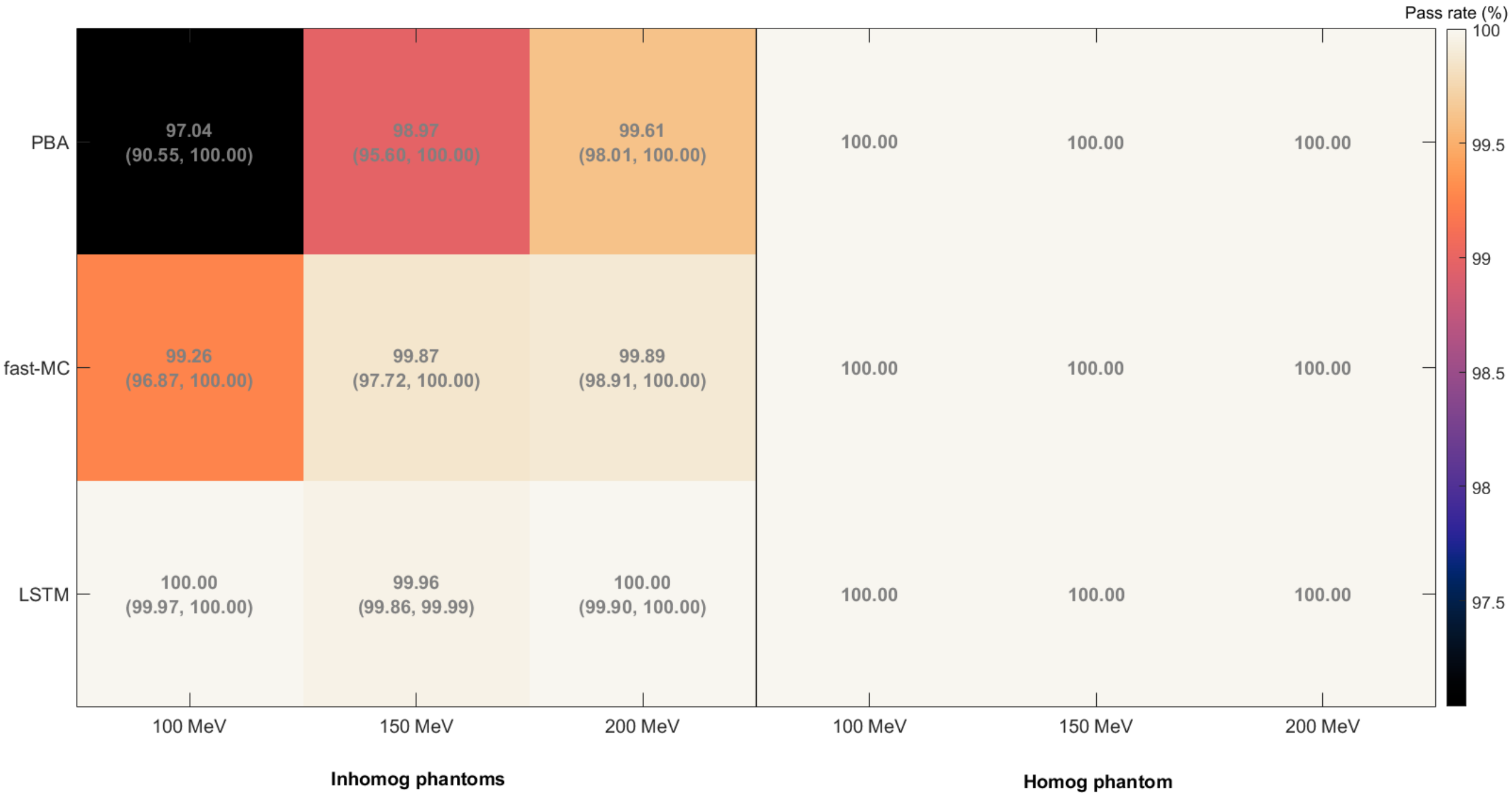

**Figure 3:** Gamma index pass rate for inhomogeneous and homogeneous phantoms. For the inhomogeneous cases, the median value is reported together with the $5^{th}$ and $95^{th}$ percentile values in brackets.

Pass rates from the 3D gamma-index analysis are reported in **Figure 4** for all patient SPB cases. For both patient cohorts, LSTM showed the highest agreement (>98.64%) with reference-MC, followed by fast-MC (>96.37%). Larger discrepancies were observed for PBA, particularly when pronounced density gradients, such as lung-tissue or cavity-tissue interfaces, were encountered along the beam path. The energy-dependent trend observed for the inhomogeneous phantom cases was also reproduced in the patient cases and was particularly evident for PBA.

Pass rates from the 3D gamma-index analysis for all TP patient cases are reported in **Figure 5**. For the lung patients (**Figure 5.a**), fast-MC showed the closest agreement with reference-MC, with a median pass rate of 99.98% at all three energies. The LSTM model achieved similarly high agreement, with median pass rates of 99.93%, 99.96%, and 99.97% at 100, 150, and 200 MeV, respectively. In contrast, PBA showed lower pass rates, with median values of 89.07%, 94.97%, and 97.08%, respectively. The improvement in PBA agreement with increasing energy is consistent with that observed for the phantom and SPB cases. The largest discrepancies were found for the patient plan characterized by the greatest amount of air along the beam path (see *Supplementary* Figure S4, *Patient 1*). Indeed, for the H&N patients (**Figure 5.b**), where substantially less air is present along the beam paths, the agreement between PBA and reference-MC improved considerably, with median pass rates of 97.89%, 98.35%, and 97.83% at 100, 150, and 200 MeV, respectively. The LSTM model maintained high pass rates, with median values of 99.75%, 99.62%, and 99.59%, respectively. Similarly, fast-MC showed median pass rates of 99.83%, 99.88%, and 99.64% at the three corresponding energies.

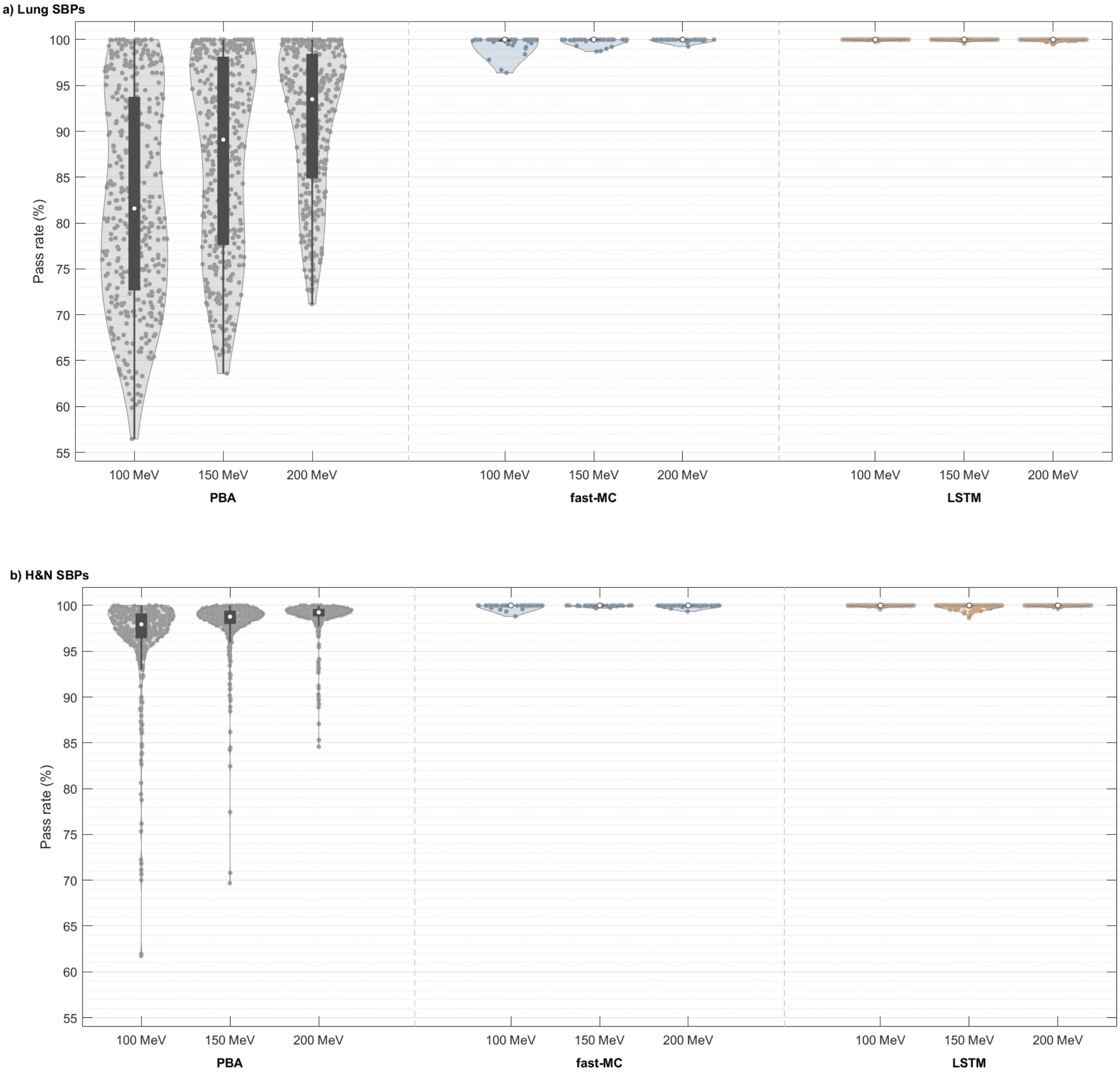

**Figure 4:** Distribution of gamma-index pass rate values for **a)** SPB lung patients and **b)** SPB H&N cases, shown for the three investigated beam energies and the three dose calculation tools. In each violin plot, the white dot indicates the median, the thick central bar represents the interquartile range, and the violin width reflects the kernel density distribution of the data.

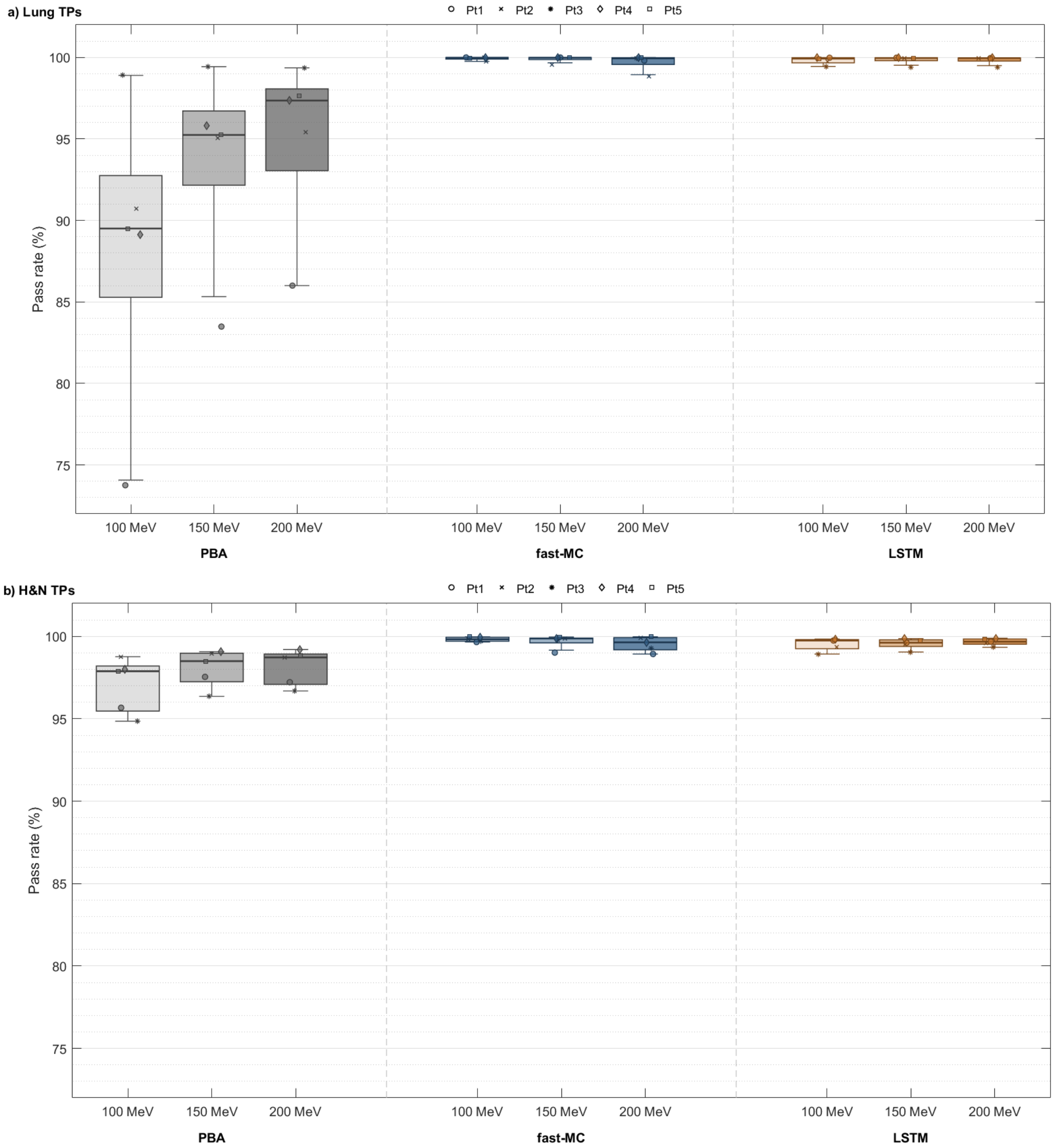

**Figure 5:** Distribution of gamma-index pass rate values for the SPB **(a)** lung and **(b)** H&N patient (Pt) cases, shown for the three investigated beam energies and the three dose calculation tools.

**Figure 6** and **Figure 7** report the dose differences for the planning target volume (PTV) and relevant organs at risk (OARs) in the lung and H&N TP cases, respectively. For the lung cases, the LSTM model showed the smallest discrepancies with respect to reference-MC, with dose differences within 1 Gy for all evaluated metrics. A similarly good agreement was observed for fast-MC for all OAR dose metrics, whereas differences in the PTV metrics reached up to 1.60 Gy at 100 MeV. For PBA, differences in the PTV metrics remained within 2 Gy, while OAR dose differences reached up to 3.70 Gy for *Patient 1* at 100 MeV. This patient also showed the lowest gamma-index pass rate for PBA (see **Figure 5** and *Supplementary* Figure S4). For the H&N cases, the LSTM model showed maximum deviations of 2.82 Gy for the PTV and 0.70 Gy for the OARs, both at 100 MeV. Larger discrepancies were observed for PBA, with maximum differences of 6.16 Gy for the PTV and 1.23 Gy for the OARs. For fast-MC, dose differences were within 1 Gy for all the metrics, except for two metrics showing discrepancies of 1.31 Gy and 1.08 Gy.

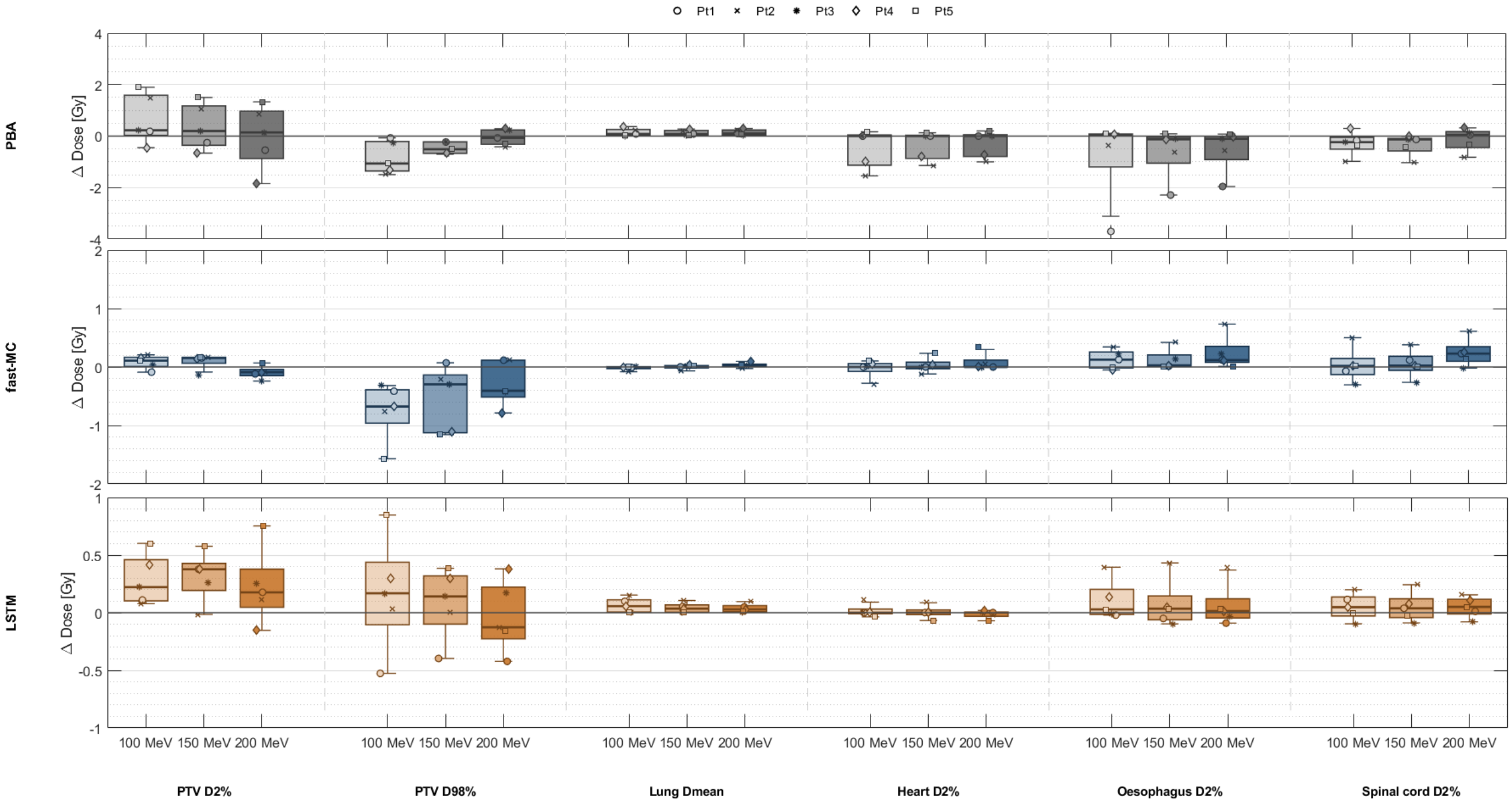

**Figure 6:** Dose differences between PBA, fast-MC and LSTM compared to reference-MC, for representative TP organs and dose metrics, for the five lung patients (Pt) and the three energies. DN indicates the dose at N% of the ROI volume, while Dmean is the average dose in the ROI.

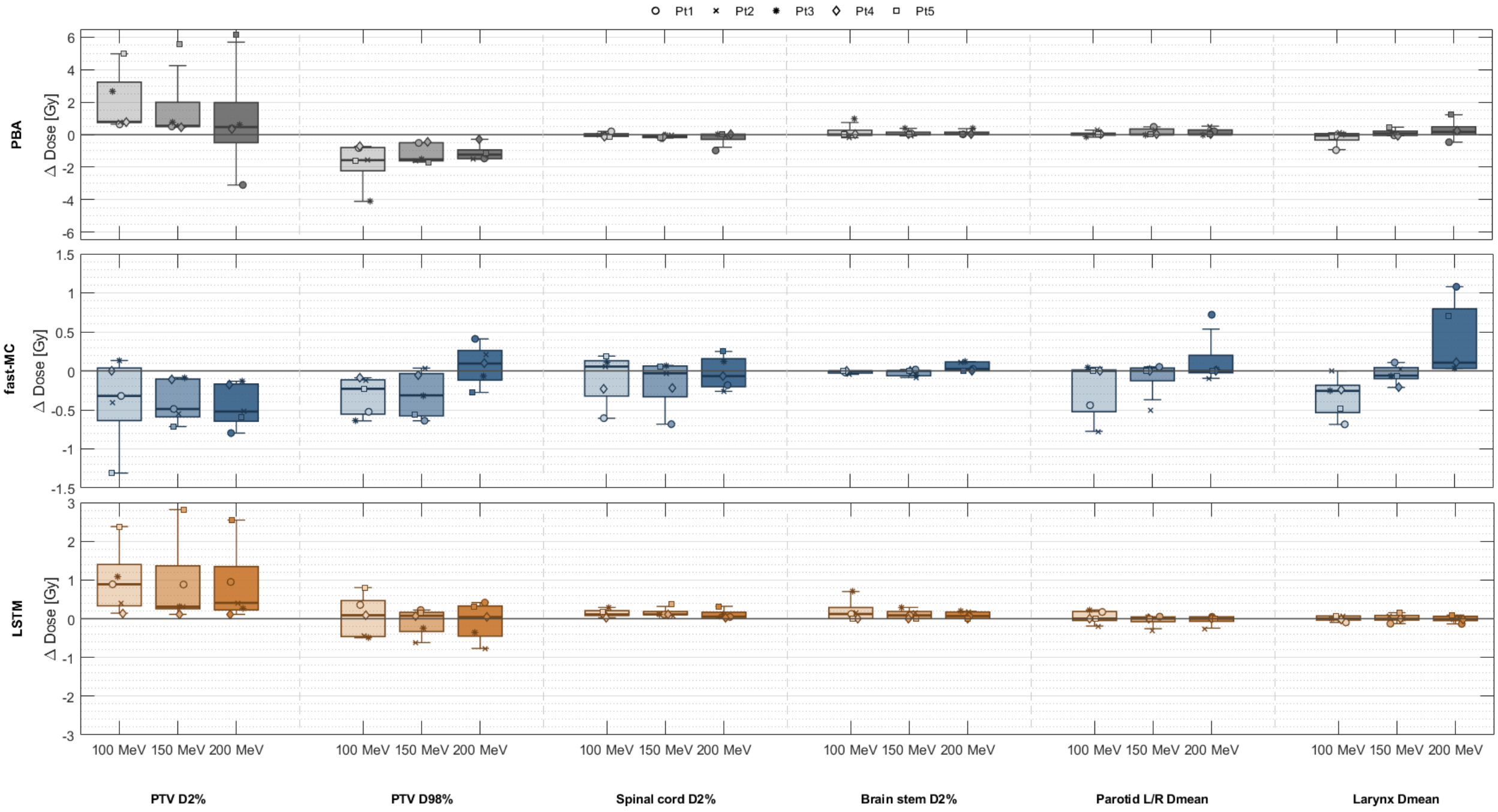

**Figure 7:** Dose differences between PBA, fast-MC and LSTM compared to reference-MC, for representative TP organs and dose metrics, for the five H&N patients (Pt) and the three energies. DN% indicates the dose at N% of the ROI volume, while Dmean is the average dose in the ROI. Parotid left or right (L/R) dose statistics are reported according to the PTV location.

As reported in **Table 2**, for SPB calculations, the LSTM showed the shortest computation time, requiring less than 20 ms per beam, making it potentially suitable for dose verification under UHDR delivery conditions. For TP calculations, fast-MC was the fastest tool, with a computation time in the order of 10 s, followed by the LSTM at around 20-30 s. In contrast, reference-MC required computation times on the order of minutes for SBPs and hours for TPs, limiting its direct applicability in a clinical workflow.

**Table 2:** Average (and standard deviation) dose calculation times for all SBP patient cases across all the energies. Dose calculation times are also reported for one exemplary lung TP case at 150 MeV (*Patient 1*: 29.4 $cm^3$ PTV volume, 4 beam angles) and one exemplary H&N TP case at 150 MeV (*Patient 2*: 83.2 $cm^3$ PTV volume, 7 beam angles).

| Dose calculation tool | SBPs average | Lung TP exemplary case | H&N TP exemplary case |
| --- | --- | --- | --- |
| Reference-MC | 13 (4) min | 459 min | 682 min |
| PBA | 17 (3) s | 114 s | 202 s |
| Fast-MC | 3 (1) s | 7.8 s | 8.3 s |
| LSTM | 0.017 (0.001) s | 26.5 s | 28.5 s |

# 4 Discussion

This study provides a comparative assessment of the main computational approaches currently available for VHEE dose calculation. Specifically, an analytical method implemented in matRad, MC approaches represented by OpenTOPAS and the fast-MC algorithm implemented in RayStation, and an AI-based approach based on an LSTM network were evaluated. OpenTOPAS was used as the reference throughout the study. The comparison was performed at three VHEE energies (100, 150, and 200 MeV) and included both simplified, heterogeneous phantom geometries and clinically relevant patient anatomies (lung and H&N cases). To our knowledge, this is the first study to directly compare analytical, MC, and AI-based dose calculation approaches for VHEE, as well as the first investigation of an AI-based method for VHEE dose calculation.

Overall, both LSTM and fast-MC showed excellent agreement with reference-MC, with median 3D gamma pass rates above 99% across the investigated cases. Larger discrepancies were observed for PBA, particularly in the presence of pronounced tissue heterogeneities. In the heterogeneous phantom, the agreement deteriorated with increasing material density, whereas in the patient cases the largest discrepancies were associated with steep density gradients along the beam path, such as lung-tissue and cavity-tissue interfaces. This behaviour is consistent with previous observations for both VHEE (Sitarz 2025, D’Andrea 2025) and proton dose calculation (Neishabouri 2021). A clear energy dependence was also observed for PBA, with agreement with reference-MC systematically improving as the VHEE energy increased from 100 to 200 MeV, likely due to reduced electron scattering and the consequent lower sensitivity to dose perturbations. This trend was consistently observed across both phantom and patient cases and is in agreement with the previous comparison between MC and PBA reported by Sitarz et al. (Sitarz 2025).

Beyond dosimetric accuracy, computational performance represents an important aspect when considering the potential application of these methods to future VHEE treatments. Among the investigated approaches, the LSTM achieved the shortest computation time for SPB dose prediction, with computational times below 20 ms. Such computational performance is particularly promising in the context of UHDR-VHEE delivery, where rapid dose prediction could potentially support real-time or near-real-time applications, including delivery monitoring, gating, and verification. Although the computation times for complete treatment plans were longer for the LSTM-based approach than for fast-MC, it should be noted that the two implementations solve distinct tasks. Fast-MC performs a forward dose calculation for predefined beamlet weights, distributing the simulated histories over the contributing beamlets according to their weights. The LSTM-based approach, in contrast, computes the dose contribution of each individual beamlet, thereby generating a complete dose influence matrix, and all reported LSTM times refer to the calculation of this matrix. Even when used for forward dose calculation, the LSTM-based approach still computes every beamlet and only avoids storing the matrix, which saves a few seconds for plans of the size considered here. Conversely, computing a dose influence matrix with fast-MC would require a statistically significant number of histories for every beamlet in the plan, resulting in considerably longer computation times. Since the LSTM-based approach achieves computation times comparable to the analytical PBA (**Table 2**) with higher accuracy (**Figure 5**), it has the potential to replace the PBA in treatment plan optimization, whereas fast-MC remains the faster option for forward dose calculation, such as plan recalculation and verification. Importantly, the computational performance reported here should not be regarded as an upper limit of the method. The present implementation was evaluated on the available hardware, and further reductions in inference time may be achievable through GPU-specific optimization, more efficient inference pipelines, and deployment on higher-performance GPU hardware.

The present study also has some limitations. The clinical evaluation was restricted to two anatomical sites, lung and H&N. These sites were selected because they contain pronounced tissue heterogeneities and therefore represent particularly challenging scenarios for dose calculation. Nevertheless, a broader evaluation is required to establish the generalizability of the observed performance across different treatment sites and anatomical conditions. Future investigations could therefore extend the comparison to additional clinical scenarios, including head and pelvis cases, and further assess the robustness of the different dose calculation approaches under a wider range of beam and patient configurations.

Another direction for future research concerns the comparison of different neural network architectures. Alternative architectures could potentially improve both the dosimetric accuracy and computational efficiency of AI-based VHEE dose calculations. In proton therapy, Transformer-based architectures have shown improved dosimetric accuracy and shorter inference times compared with previously published LSTM-based models (Pastor-Serrano 2022). More recently, Neishabouri et al. (Neishabouri 2025) demonstrated that incorporating convolutional operations into LSTM layers improves dose prediction accuracy, particularly in heterogeneous media, by better preserving spatial correlations. Similar benefits could be expected for VHEE dose calculations, particularly at tissue interfaces, where accurate modelling of lateral electron scattering is essential. However, the potential advantages of these alternative architectures remain to be established through systematic comparisons under identical training and testing conditions.

Finally, the dosimetric accuracy of the investigated dose calculation methods should be further assessed against experimental measurements. Although VHEE RT is not yet clinically available, several initiatives worldwide are pursuing its clinical implementation, including the FRATHEA project (Institut Curie, CEA and Thales, France) (Institut Curie 2026) and FLASHDEEP (CERN, CHUV and THERYQ, Switzerland) (Rossi 2024). In parallel, research facilities and accelerator development projects, such as CLEAR (CERN, Switzerland) (Whitmore et 2024), CLARA (Daresbury Laboratory, UK) (Angal-Kalinin 2024), SAFEST (Sapienza University and INFN, Italy) (Giuliano 2025), and the compact VHEE accelerator project at Tsinghua University (China) (Li 2025), are contributing to the technological and experimental development of VHEE RT, representing an essential step towards its clinical implementation.

## 5 Conclusions

This study presents the development and validation of an LSTM-based dose calculation method for VHEE RT, compared with existing approaches in both simplified and clinical geometries. The proposed method achieved dosimetric accuracy comparable to that of MC algorithms while offering high computational efficiency at the single pencil beam level. Such performance is particularly promising for UHDR-VHEE delivery, potentially supporting real-time or near-real-time applications, including delivery monitoring, gating, and verification. These findings highlight the potential of the LSTM-based approach for the future clinical implementation of VHEE RT, particularly in the UHDR regime.

## Supporting material

Additional supporting information can be found in the Supplementary Material document.

# Supplementary material

**Version typeset:** December 18, 2026

## S.1 Phantoms

### S.1.1 Geometry definition

A total of 2815 water-phantom geometries containing cuboid inhomogeneities were generated by randomly sampling the insert material, size, and position. The insert material was randomly selected from a restricted list of 9 Geant4-NIST database materials (NIST 2025) (**Table S1**).

Teflon and titanium inserts, although not tissue-equivalent, were included as high-density extreme cases representative of patients with prostheses, allowing the dose calculation methods to be tested over a broad density range (Abd-Elaziem 2024).

The computed tomography DICOM files of the phantoms, used as input for the different dose calculation tools, were generated based on the clinical Hounsfield Unit-to-mass density calibration curve for the Institut Curie (Paris, France) 120 kVp single-energy computed tomography (CT) scanner. At 3071 Hounsfield Unit HU, the curve saturates at a mass density value of 2.982 $g/cm^3$. The same calibration curve was used for all phantoms (and patient cases) and for all the dose calculations, except the long-short term memory (LSTM) model, for which the CT Hounsfield Unit values were normalized before dose calculation.

The cuboid inhomogeneities had a fixed extension of 6 cm in one transverse direction, while their size along the other transverse direction and along the beam axis was randomly sampled between 0.2 and 1.4 cm, corresponding to volumes ranging from 0.24 to 11.76 $cm^3$. Their positions were randomly sampled within the phantom, with transverse shifts up to ±3 cm and beam-axis positions constrained to keep each inhomogeneity fully inside the water box. With this sampling strategy and one fixed extension, all inhomogeneities intersected the phantom center in the transverse plane, while their position along the beam direction was randomly varied within the phantom boundaries.

**Table S1:** List of inhomogeneity materials, selected from Geant4-NIST material database (NIST 2025).

| Geant4 material | Density [$g/cm^3$] | Ionization energy [eV] |
| --- | --- | --- |
| *G4_AIR* | 0.001205 | 85.7 |
| *G4_LUNG_ICRP* | 1.05 | 75.3 |
| *G4_ADIPOSE_TISSUE_ICRP* | 0.92 | 63.2 |
| *G4_WATER* | 1.00 | 75.0 |
| *G4_MUSCLE_SKELETAL_ICRP* | 1.04 | 75.3 |
| *G4_B100_BONE* | 1.45 | 85.9 |
| *G4_BONE_CORTICAL_ICRP* | 1.85 | 106.4 |
| *G4_TEFLON* | 2.20 | 99.1 |
| *G4_Ti* | 4.54 | 233.0 |

### S.1.2 Dose comparison

The pass rate distributions for the inhomogeneous phantoms are reported in **Figure S1-S3**, grouped by inhomogeneity material. Each inhomogeneity material has 220 different samples for LSTM and pencil-beam algorithm (PBA), while only 5 samples for fast-Monte Carlo (MC).

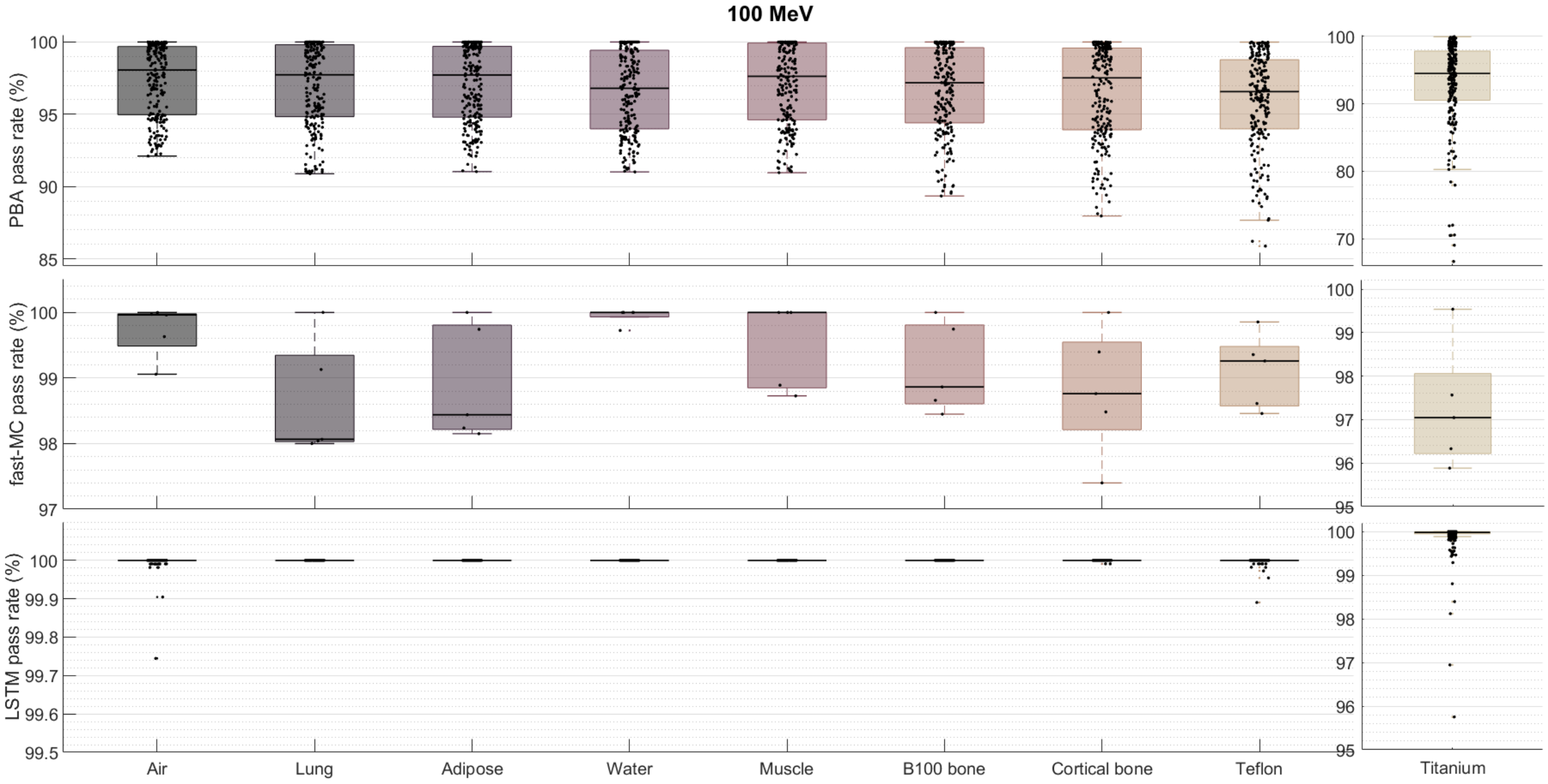

**Figure S1:** Pass rate distributions for 100 MeV single-pencil beam in inhomogeneous phantoms, grouped by inhomogeneity material. The titanium dataset is shown with a separate y-axis for readability.

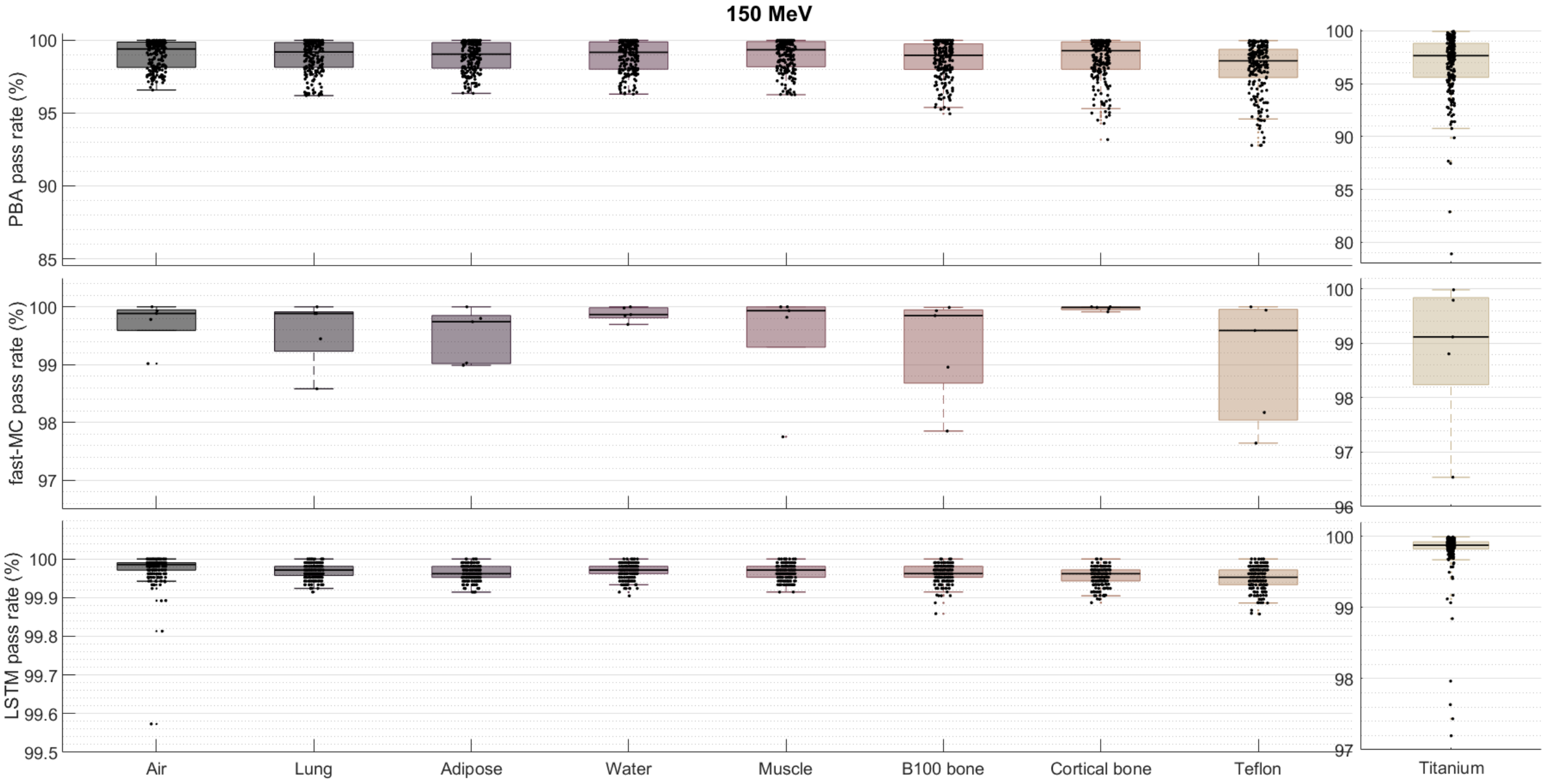

**Figure S2:** Pass rate distributions for 150 MeV single-pencil beam in inhomogeneous phantoms, grouped by inhomogeneity material.The titanium dataset is shown with a separate y-axis for readability.

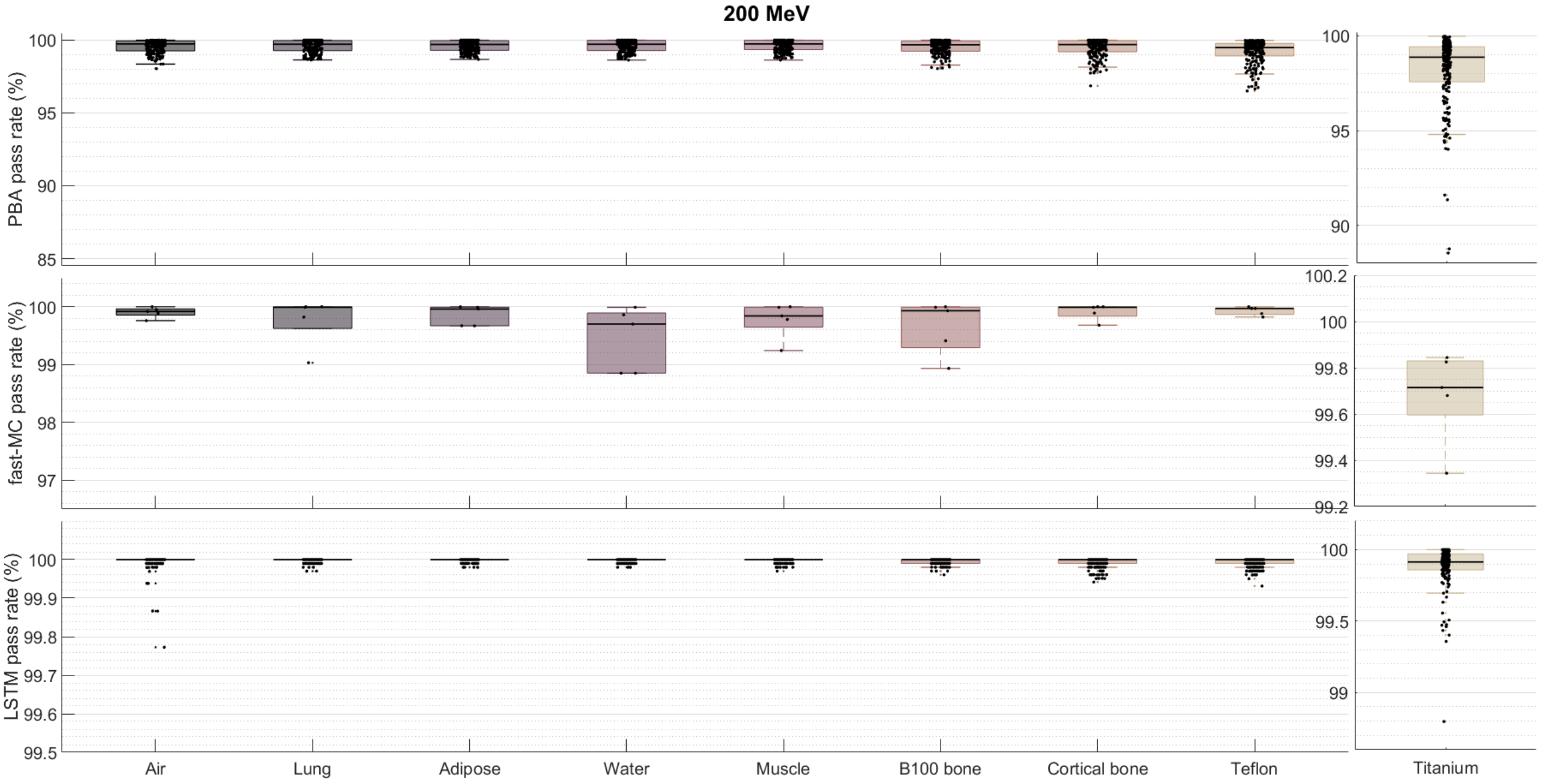

**Figure S3:** Pass-rate distributions for 200 MeV single-pencil beam in inhomogeneous phantoms, grouped by inhomogeneity material. The titanium dataset is shown with a separate y-axis for readability.

# S.2 Patient cases

## S.2.1 Plans definition

**Table S2** summarizes the main geometrical and dosimetric features of the patient treatment plan (TP) cases. All selected unseen patients had previously undergone volumetric modulated arc therapy (VMAT) treatment at Institut Curie. The very-high energy electron (VHEE) plans were generated using the original VMAT clinical goals and main dose optimization objectives for plan optimization in matRad.

**Table S2:** Main geometrical and dosimetric features of the patient TP cases.

| Patient case | PTV volume [cm3] | Prescribed PTV dose [Gy] | # VHEE beams and angles [deg] |
| --- | ---: | ---: | ---: |
| *Pt 1 lung* | 29.4 | 50 | 4 [0 160 220 270] |
| *Pt 2 lung* | 152.8 | 50 | 3 [70 120 180] |
| *Pt 3 lung* | 6.0 | 36 | 3 [10 60 340] |
| *Pt 4 lung* | 15.9 | 60 | 5 [0 205 245 290 325] |
| *Pt 5 lung* | 5.7 | 48 | 7 [155 170 195 220 260 285 310] |
| *Pt 1 H&N* | 112.5 | 70 | 4 [20 70 130 230] |
| *Pt 2 H&N* | 83.2 | 59.4 | 7 [44 100 156 200 250 300 352] |
| *Pt 3 H&N* | 325.6 | 30 | 5 [15 180 228 276 324] |
| *Pt 4 H&N* | 120.1 | 30 | 6 [0 15 165 210 230 325] |
| *Pt 5 H&N* | 13.6 | 70 | 4 [36 90 290 343] |

## S.2.2 Dose comparison

**Figure S4** shows the gamma-index analysis for the lung treatment-plan case with the lowest agreement for PBA, corresponding to *Patient 1*. The discrepancies between PBA and reference-MC are mainly localized within the lung, particularly in low-density regions, and result in gamma pass rates below 90% for all investigated energies.

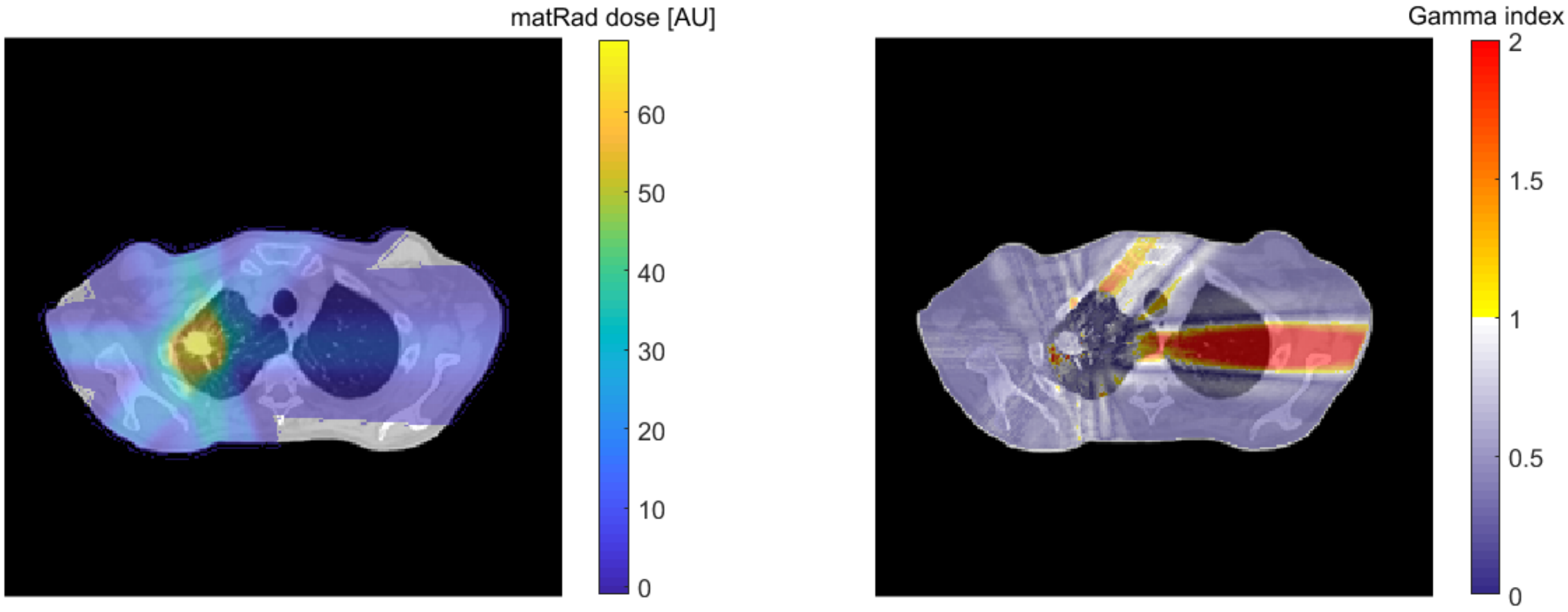

**Figure S4:** Example axial slice for the treatment plan of *Patient 1* at 150 MeV, showing the dose distribution calculated with PBA-matRad (left) and the corresponding gamma-index map obtained from the comparison between PBA-matRad and reference-MC (right).